\documentclass[a4paper,11pt]{article}
\usepackage{pos}

\usepackage{amsmath,amssymb}
\usepackage{amsmath,amssymb}
\usepackage{graphicx}
\usepackage{booktabs}

\title{Report WG1: Structure Functions and Parton Densities}
\author*[a,b]{Alberto Accardi}
\author[c]{Claire Gwenlan}
\author[d]{Klaus Rabbertz}

\affiliation[a]{Christopher Newport University, Newport News, Virginia 23606, USA}
\affiliation[b]{Jefferson Lab, Newport News, Virginia 23606, USA}
\affiliation[c]{Department of Physics, Oxford University, Oxford, United Kingdom}
\affiliation[d]{Institute of Experimental Particle Physics, Karlsruhe Institute of Technology, Karlsruhe, Germany}

\emailAdd{accardi@jlab.org}

\abstract{The Working Group 1 session of DIS2026 covered a broad range of developments in structure functions, parton distribution functions, and their applications. Several common themes emerged across the presentations: the increasing precision of global QCD analyses and the corresponding need for a more complete treatment of experimental and theoretical uncertainties; renewed attention to nuclear dynamics and power corrections; progress toward higher perturbative orders and lattice determinations of parton distributions; the extension of global analyses to semi-inclusive observables and non-proton targets; and the development of new statistical and computational tools. We summarize these developments and emphasize their connections rather than attempting an exhaustive account of the individual contributions. Attention is given to the interplay between new JLab and LHC data, the treatment of correlations and model uncertainties, and the opportunities offered by the future Electron-Ion Collider.}

\renewcommand{\hookAfterAbstract}{%
\vskip1cm\par\bigskip
\textsc{Preprint number}: JLAB-THY-26-5005}

\FullConference{The 33rd International Workshop on Deep Inelastic Scattering and Related Subjects (DIS2026)\\
4 - 8 May 2026\\
Bologna, Italy\\}

\begin{document}
\maketitle

%%%%%%%%%%%%%%%%%%%%%%%%%%%%%%%%%
%%  MAIN TEXT
%%%%%%%%%%%%%%%%%%%%%%%%%%%%%%%%%

\section{Introduction}

Working Group 1 (WG1) of DIS2026, devoted to ``Structure Functions and Parton Densities'', brought together a broad cross-section of current QCD phenomenology. The talks ranged from global determinations of proton and nuclear PDFs to lattice calculations, fragmentation functions, semi-inclusive DIS, higher-order perturbative calculations, and new statistical tools for PDF fitting. There were also several contributions aimed at extracting Standard Model parameters from the same global analyses. The breadth is perhaps unavoidable: while structure functions remain one of the cleanest ways of testing the partonic description of hadrons, PDFs connect a variety of processes and measurements performed across a large range of energies.

Rather than summarizing every contribution \cite{DIS2026WG1}, we organize this write-up around themes that emerged from the WG1 discussions. A first is the continuing increase in experimental and theoretical precision. New data from Jefferson Lab, RHIC and the LHC are being incorporated into increasingly sophisticated global analyses, while perturbative calculations are being pushed toward N$^3$LO. As the nominal uncertainties become smaller, however, the treatment of correlations, theoretical model dependence, and even ``errors on errors'' become increasingly important. 

A second theme is that precision does not necessarily require one to select data in a kinematics that allows a clean leading-twist theoretical description.  Several contributions revisited nuclear effects, target-mass corrections and power-suppressed contributions. This is particularly important at large $x$, where low-energy data contain valuable information on the valence PDFs but also probe precisely the region in which the leading-twist approximation becomes less complete, and phase space restrictions can enhance threshold logarithms, making their resummation important. Conversely, precise PDFs allow one to probe partonic dynamics in nuclear targets.

Finally, there is a strong sense that the community is preparing for a change in scale. The EIC will provide a new combination of precision, kinematic reach, and flavor sensitivity. Several WG1 contributions therefore addressed not only what can already be extracted from existing data, but also which theoretical and phenomenological ingredients need to be in place before EIC data arrive.

\section{Global PDF analyses: more data, more precision, more questions}

The global PDF analysis program continues to develop along several complementary lines. Presentations from the CT, NNPDF, CJ and MSHT collaborations illustrated differences in strategy, but also considerable convergence in the questions being addressed.

P.~Nadolsky presented the plans for the next CT release, CT25, which is intended to provide several PDF sets optimized for different purposes~\cite{Nadolsky:DIS2026}, and, in a companion contribution, A. Courtoy discussed parametrization and prior biases in CT PDF determinations \cite{Courtoy:DIS2026}. In addition to a standard NNLO set for the best-constrained kinematic regions, the proposed variants address large- and small-$x$ extrapolations, proton--deuteron effects, and flat-prior parametrizations. An interesting accompanying development is the CTEQ--TEA ``Parton Cloud'' repository, containing hundreds of fits and providing not only alternative PDF representations, but also a practical means of exploring the extent to which a nominal PDF uncertainty depends on parametrization choices.

F.~Hekhorn discussed the forthcoming NNPDF4.1 analysis~\cite{Hekhorn:DIS2026}. The update will incorporate new LHC measurements and an expanded treatment of theory-related uncertainties. The calculation pipeline makes use of NNLO grids generated from MATRIX and NNLOJET predictions, while computational developments include increased use of GPUs. An important aspect of the presentation was the explicit attention to dataset consistency. With the quantity and precision of collider data continuing to increase, a global fit is becoming as much an exercise in understanding the compatibility of datasets and their correlated systematics as in obtaining a best-fit PDF.

The CJ26 analysis provides a complementary perspective, focusing on the large-$x$ region without relying on LHC data~\cite{Accardi:DIS2026}. The full JLab 6~GeV DIS dataset and the first published JLab 12~GeV measurements substantially increase the amount of information available in the valence region. The analysis simultaneously addresses target-mass corrections, higher-twist contributions, and nuclear effects in deuterium. The main lesson is that low-energy data should not necessarily be discarded in the pursuit of precision PDFs: if the relevant physics is modeled and its uncertainty assessed, these data provide information that is difficult to obtain elsewhere.

R.~Thorne described developments in MSHT, including the incorporation of high-$x$ and dijet data and a renewed investigation of target-mass and higher-twist effects, with the latter not necessarily confined to large-$x$ even at N$^3$LO~\cite{Thorne:DIS2026}. Particularly interesting was the discussion of correlated systematic uncertainties and ``errors on errors''. A smoother random-walk correlation model for two-point systematics was proposed as an alternative to more rigid correlation assumptions. This reflects a broader issue encountered throughout WG1: once experimental errors become small, assumptions about their correlation structure can become as important as the nominal size of the errors themselves.

\section{Nuclear effects and the large-$x$ problem}

Nuclear effects appeared prominently in WG1. This is a useful reminder that several of the most important proton PDF constraints are obtained indirectly from nuclear targets and, conversely, that these can be usefully studied using high-energy scattering methods. 

The separation of $u$ and $d$ PDFs at large $x$ remains a central example. Deuteron DIS provides access to the neutron structure function, but the extraction necessarily involves nuclear corrections. The CJ26 analysis treats nucleon off-shell effects together with the PDFs and power corrections, and uses the enlarged JLab dataset to improve the separation of these contributions~\cite{Accardi:DIS2026}. The 6~GeV measurements provide particularly strong constraints on the size and shape of power corrections, while the 12~GeV data extend the $Q^2$ lever arm and consequently provide additional discrimination between leading-twist and power-suppressed contributions. See also R.~Petti's talk for a discussion of $A=3$ target nuclei \cite{Petti:DIS2026} and S.~Kumano's talk reminding us of the potential of $F_{\rm L}$ measurements in studying parton dynamics in light nuclei \cite{Kumano:DIS2026}.

The nuclear question is not restricted to deuterium. A.~Kusina presented a Markov-chain Monte Carlo approach to PDF fitting which was also applied to nuclear PDFs~\cite{Kusina:DIS2026}. One advantage of sampling the likelihood directly is that it makes it possible to examine structures that can be hidden by a Gaussian approximation, such as non-Gaussian parameter correlations and multiple minima. This is important for nuclear PDFs, where several sources of uncertainty can be strongly correlated.

The nCTEQ developments presented by T.~Jezo and J.~Wissmann provide another example. The nCTEQ26 analysis~\cite{Jezo:DIS2026} incorporates a broad selection of LHC and JLab data, while a corresponding open-heavy-flavor analysis \cite{Wissmann:DIS2026} investigates the impact of using a SACOT treatment and of removing quarkonium data. The comparison illustrates how apparently technical choices in the theoretical description can propagate into the extracted nuclear gluon and quark distributions.

Complementary proton-collision observables can be compared in a global QCD analysis with constraints obtained from nuclear targets. B.~Surrow presented new STAR measurements of $W$ production at $\sqrt{s}=500$ and $510$~GeV, which probe the light antiquark distributions in the region $x\sim0.1$--$0.3$~\cite{Surrow:DIS2026}. W.~Ma discussed forward/backward $Z$ asymmetries at the LHC as another way of accessing the $\bar d/\bar u$ ratio~\cite{Ma:DIS2026}. The comparison of these observables with proton--deuteron information raises interesting questions about the consistency of the nuclear corrections used in different analyses. 
Similarly, strange PDF extraction will benefit from analysis of proton data such as $W+c$ \cite{MelnitchoukStrangeness:DIS2026} and the $(W^+ + D^-)/(W^-+D^+)$ ratio \cite{Alanko:DIS2026} in $p+p$ collisions at the LHC. These can be compared to $\nu+A$ DIS processes, where NNLO calculations have the potential to alleviate current tensions \cite{Yrjaneheikki:DIS2026}.

This convergence of proton and nuclear phenomenology is one of the recurring messages of the session. Nuclear corrections are no longer simply a correction applied to an auxiliary dataset. They can propagate directly into the uncertainties of quantities that are subsequently used in proton phenomenology, and can provide insights of their own into the dynamics of nuclear matter itself.

\section{Toward N$^3$LO and beyond}

A second major development is the continuing push toward higher perturbative orders. F.~Giuli presented fits of DIS data at approximate N$^3$LO using xFitter~\cite{Giuli:DIS2026}, and F.~Hekorn the NNPDF progress towards a new PDF release \cite{Hekhorn:DIS2026}. M.~Guzzi discussed the corresponding CT effort, including the ongoing implementation of the ACOT-$\chi$ general-mass variable-flavor-number treatment~\cite{Guzzi:DIS2026}. T.~Cridge presented the MSHT approach, including theory nuisance parameters intended to propagate perturbative uncertainties into the PDF determination~\cite{CridgeMSHT:DIS2026}.

The completion of the four-loop non-singlet splitting functions, discussed by V.~Sotnikov, removes one of the limitations towards fully systematic N$^3$LO evolution~\cite{Sotnikov:DIS2026}. Bonvini also presented new results on small-$x$ resummation for splitting functions, including their implications for PDF determination~\cite{Bonvini:DIS2026}. The remaining challenge is therefore increasingly one of assembling the many individual ingredients consistently into a global framework.

There is an interesting phenomenological consequence. Increasing the perturbative order does not automatically reduce uncertainty. Rather, it changes its character. Missing-higher-order uncertainties become smaller in some observables, but their correlations across processes and kinematic bins can become more relevant. This was reflected in M.~Bonvini's discussion of more physics-motivated treatments of missing-higher-order uncertainties~\cite{BonviniCorrelations:DIS2026}. Instead of treating scale variations as a purely procedural prescription, the aim is to exploit information about the underlying perturbative expansion and similarities between observables. A ``Bayesianised'' treatment was discussed alongside more agnostic possibilities.

This development connects directly to PDF fitting. The PDF uncertainty and the theory uncertainty of the observable used to constrain the PDF cannot always be cleanly separated. The increasing use of theory nuisance parameters, profiling, and explicit model variations is therefore likely to become an important field of study of future global analyses.

\section{Lattice PDFs and a broader view of hadron structure}

Lattice QCD is becoming an increasingly visible component of the PDF landscape. The WG1 contributions illustrated both substantial progress and the difficulty of connecting lattice observables to the same parton distributions extracted from experiment.

For Mellin moments, E.~Taggi discussed calculations of the third moment, with fourth moments under development, for unpolarized, polarized and transversity distributions~\cite{Taggi:DIS2026}. A central issue is contamination from excited states. Combinations of local three-point operators can reduce this contamination, but the resulting moments still require careful matching to continuum QCD. The comparison with phenomenological fits also suggests systematic differences that must be understood before lattice determinations can provide precision constraints.

The alternative is to calculate PDFs directly in $x$ space. M.-H.~Chu presented a unified neural-network strategy combining complementary information from LaMET and Schwinger--Dyson-equation approaches~\cite{Chu:DIS2026}. H.-W.~Lin reported progress on the sea-quark asymmetry, with indications of a positive $\bar d-\bar u$ distribution~\cite{Lin:DIS2026}. These calculations illustrate a rapidly developing area in which lattice methods are moving beyond isolated moments toward more direct information about the $x$ dependence.

The long-term goal is not necessarily to replace global fits with lattice calculations. Rather, lattice information can provide qualitatively different constraints and may eventually help stabilize poorly determined directions in global PDF parameter space. Combining the two approaches consistently will require careful treatment of renormalization, matching, correlations, and the different sources of uncertainty.

The same broadening of perspective is visible in the interest in non-proton PDFs. M.~Sargsian discussed a spectral
function representation of valence structure in hadrons in which two- and three-quark correlations influence the large-$x$ behavior of the proton and provide a possible connection to the observed behavior of pion valence distributions~\cite{Sargsian:DIS2026}. W.~Melnitchouk presented a simultaneous QCD analysis of pion and kaon PDFs, finding indications of a harder gluon distribution in the pion and SU(3)-breaking effects in the kaon valence sector~\cite{Melnitchouk:DIS2026}. Tagged DIS measurements at JLab and pion/kaon-induced Drell-Yan measurements such as at AMBER \cite{Earnshaw:DIS2026} could provide important tests of these ideas.

Photons constitute another increasingly relevant parton distribution. M.~Chithirasreemadam presented VALO1.0, a photon PDF obtained from global analyses of the photon structure function, while A.~Staśto discussed open-charm photoproduction in ultraperipheral Pb--Pb collisions~\cite{Chithirasreemadam:DIS2026,Stasto:DIS2026}. These developments are particularly relevant for precision photon-induced processes at the LHC and, eventually, at the EIC.

\section{Semi-inclusive observables: from fragmentation to hadronization}

Semi-inclusive DIS is becoming an increasingly quantitative component of the global analysis program. J.~Gao presented the NPC23 global pion and kaon fragmentation functions, including Hessian and scale uncertainties and information from $e^+e^-$ annihilation, SIDIS and hadron-in-jet measurements at the LHC~\cite{Gao:DIS2026}. The latter provide direct sensitivity to the gluon fragmentation function and help complement the flavor information obtained from SIDIS.

T.~Sharma discussed the development toward NNFF2.0~\cite{SharmaNNFF:DIS2026}. Here the emphasis is not simply on producing a new fit, but also on rebuilding the computational infrastructure needed for a broader global analysis. Time-like evolution through EKO, a reworked pineAPPL framework, and a ``virtual hadron factory'' provide the ingredients for systematically extending the analysis to additional datasets and higher orders.

On the hard-scattering side, T.~Gehrmann presented a complete NNLO calculation for SIDIS and demonstrated improved perturbative convergence and opportunities for flavor separation with existing CERN data~\cite{Gehrmann:DIS2026}. F.~Ventola discussed the separate resummation of large-$x$ and large-$z$ logarithms, emphasizing that SIDIS contains potentially important higher-order effects in both limits~\cite{Ventola:DIS2026}. These calculations are particularly timely because the same observables could be revisited with substantially improved precision at the EIC. 

The other side of semi-inclusive physics is hadronization in a nuclear environment. M.~Stolarski presented updated COMPASS collinear pion and kaon multiplicities for proton and deuteron targets, including new radiative corrections of order several percent~\cite{Stolarski:DIS2026}. H.~Hakobyan discussed new JLab measurements of multiplicity ratios and transverse-momentum broadening with a range of nuclear targets~\cite{Hakobyan:DIS2026}. The JLab program is expanding both the kinematic coverage and the range of identified hadrons, providing an opportunity to study energy loss, absorption, and transverse-momentum broadening in a controlled environment.

These developments make semi-inclusive observables an increasingly natural part of the precision PDF program. They also make the theoretical problem more demanding: PDFs, hard scattering, fragmentation, radiative corrections, and hadronization effects have to be controlled simultaneously.

\section{New statistical tools and the extraction of Standard Model parameters}

Several WG1 contributions focused not on a particular dataset but on the methodology of global analysis. P.~Paakkinen discussed methods for updating Hessian PDF sets when new data or theoretical predictions become available, including the possibility of removing information from an existing fit~\cite{Paakkinen:DIS2026}. This is particularly useful in a fast-moving experimental environment, where a complete global refit may be unnecessarily expensive for every new measurement.

V.~Schütze Sánchez presented COLIBRI, an open-source framework designed for systematic model comparisons, methodological benchmarking, and weighted combinations of PDF fits~\cite{Schuetze:DIS2026}. A useful feature is the possibility of fitting user-defined PDF parametrizations with different inference methods, including Bayesian approaches. This reflects a broader desire within the community to make global fitting software more modular and reproducible.

A.~Kusina's Markov-chain approach provides a complementary route to uncertainty estimation~\cite{Kusina:DIS2026}. Direct sampling of the likelihood can reveal non-Gaussian structures and multiple minima that may be obscured by a Hessian representation. R.~Schöfbeck demonstrated another emerging possibility: neural simulation-based inference using unbinned detector-level information~\cite{Schoefbeck:DIS2026}. If such methods can be incorporated reliably into global analyses, they may reduce information loss associated with traditional binning and unfolding procedures.

The increasing sophistication of the statistical machinery is also motivated by the growing ambition of PDF analyses. Several talks addressed simultaneous or correlated determinations of PDFs and Standard Model parameters. T.~Cridge discussed theoretical uncertainties in determinations of $\alpha_{\rm s}$, including the difficulty posed by shape observables such as $Z$ transverse momentum~\cite{Cridge:DIS2026}. T.~Sharma and J.~ter Hoeve presented complementary CT and NNPDF determinations of the interplay of $m_t$, $\alpha_{\rm s}$, and the gluon PDF~\cite{Sharma:DIS2026,terHoeve:DIS2026}. The resulting top-quark mass were around $172$--$173$~GeV, but the important methodological point is the strong correlation between the extracted parameters.

QED effects in PDFs were also revisited by Cridge, while A.~Arbuzov discussed QED corrections in a Drell--Yan model process and their implications for factorization-scale choices~\cite{CridgeQED:DIS2026,Arbuzov:DIS2026}. R.~Whitehill presented a proposal to incorporate parity-violating DIS asymmetries into a JAM PDF analysis, with the potential to provide information on nucleon strangeness and the weak mixing angle~\cite{Whitehill:DIS2026}. Such measurements emphasize once again that PDF fits are increasingly being used as multipurpose precision tools rather than simply as determinations of universal parton densities.

\section{New data and the road to the EIC}

The experimental input to global analyses is expanding rapidly. The new STAR $W$ data, the recent LHC measurements, and the continuing JLab program all provide information in regions where existing PDF uncertainties remain significant. Y.~Go presented new sPHENIX measurements, including isolated-photon and jet production in proton--proton collisions~\cite{Go:DIS2026}. Z.~Hubáček discussed new ATLAS proton--oxygen and proton--proton measurements, including charged-particle production, angular coefficients, and dijet observables~\cite{Hubacek:DIS2026}. These measurements illustrate the range of new information becoming available for proton and nuclear PDF analyses.
At the same time, the community is preparing for the EIC. S.~Maple and J.~Jiménez-López showed that meaningful structure-function measurements could already be obtained with an integrated luminosity of order $1\,\mathrm{fb}^{-1}$ per center-of-mass energy~\cite{Maple:DIS2026,JimenezLopez:DIS2026}. Combining two energies with existing HERA data can provide sufficient $y$ leverage for extracting $F_2$ and $F_{\rm L}$, while an additional lower-energy run would substantially improve the $F_{\rm L}$ coverage. Even this early dataset could significantly improve the valence and gluon PDFs.

The longer-term possibilities are broader. Maple discussed the prospects for a precision determination of $\alpha_{\rm s}$, while H.~Khanpour presented projections for helicity PDFs based on combined DIS and SIDIS data~\cite{Maple:DIS2026,Khanpour:DIS2026}. The EIC therefore has the potential to contribute to both unpolarized and polarized global analyses over a wide range of $x$ and $Q^2$.

Precision measurements also place new demands on theory. B.~Badelek emphasized the need for reliable structure-function parametrizations over the full region relevant for radiative corrections, including the transition between low-$Q^2$ vector-meson-dominance physics and high-$Q^2$ partonic dynamics~\cite{Badelek:DIS2026}. M.~Seppälä presented a two-loop light-cone perturbation-theory calculation as a step toward precision observables with a more transparent partonic interpretation~\cite{Seppala:DIS2026}. The message is straightforward: the experimental precision expected at the EIC will only be useful if the corresponding radiative and perturbative calculations are developed to comparable accuracy.

\section{Conclusions}

The discussions in WG1 highlighted both the progress in global PDF determinations and the challenges that remain. New data and higher-order calculations are extending the precision and kinematic reach of global analyses, while studies of nuclear effects, power corrections, and hadronization continue to test the limits of the standard partonic description. These developments are closely connected: extracting reliable PDFs and fundamental parameters requires control of both experimental and theoretical uncertainties.

A recurring theme was the need to understand not only the size of uncertainties, but also their origin and correlations. Improved fitting methods, alternative treatments of theoretical uncertainties, and more flexible tools for comparing models offer complementary ways to assess the robustness of results. The growing precision of the data makes these questions increasingly important.

Looking ahead, new measurements at Jefferson Lab and elsewhere will sharpen constraints on large-$x$ PDFs, nuclear dynamics, and related observables. The EIC will extend this program into new kinematic regimes, provided that its anticipated precision is matched by equally careful treatment of theory and experimental systematics. The WG1 discussions thus pointed to a common goal: turning increasingly precise data into reliable, transparent, and interpretable knowledge of partonic structure.

%%%%%%%%%%%%%%%%%%%%%%%%%%%%%%%%%
%%  Acknowledgments
%%%%%%%%%%%%%%%%%%%%%%%%%%%%%%%%%

\section*{Acknowledgments}

This material is based upon work supported by the U.S. Department of Energy, Office of Science, Office of Nuclear Physics under Contract No. 89243126CSC000213 and DE-AC05-06OR23177. The initial draft was generated with the aid of ChatGPT-6.1 Luna using the summary talk slides and a link to the session's agenda. The authors reworked, validated, and take full responsibility for the final output.

%%%%%%%%%%%%%%%%%%%%%%%%%%%%%%%%%
%%  REFERENCES
%%%%%%%%%%%%%%%%%%%%%%%%%%%%%%%%%

%\bibliographystyle{unsrt}
\bibliographystyle{JHEP}
\bibliography{DIS2026_WG1.bib}

\end{document}